# Extreme-ultraviolet Vortex Frequency Combs from Light-Spring–Driven Plasma High Harmonics

*Yuanxin Chang, Xiaomei Zhang*, Meng Ge, Rongxuan Liu, Yue-Yue Chen, Qingzheng Lv and Baifei Shen**

Y. Chang, X. Zhang, M. Ge, R. Liu, Y. Y. Chen, B. Shen
Department of Physics, Shanghai Normal University, Shanghai 200234, China
E-mail: bfshen@shnu.edu.cn; zhxm@shnu.edu.cn
Q. Lv
Graduate School of China Academy of Engineering Physics, Beijing 100193, China

Funding: This study was supported by the National Natural Science Foundation of China (grant numbers 12475247, 12535015 and U2530213).

High-harmonic generation (HHG) from relativistic plasma surfaces offers a promising route to bright extreme-ultraviolet radiation, yet its application to frequency-comb generation has remained elusive because of phase instability, surface fluctuations, and the lack of an intrinsic repetition structure. Here, we show that a light spring can impose short time deterministic spatiotemporal phase locking on plasma HHG and enable the generation of vortex frequency combs (VFCs). Three-dimensional particle-in-cell simulations reveal pronounced odd harmonics from a solid-density plasma target driven by a relativistic-intensity light spring, each resolving into multiple discrete and equally spaced spectral lines. The line spacing is inherited from the equally spaced frequency components of the driver, while the orbital angular momentum (OAM) structure of the light spring is transferred to the emitted radiation, so that each comb tooth carries a well-defined OAM. As a result, every harmonic order forms its own vortex frequency comb. We further find that both the number of comb teeth and their OAM increase with the harmonic order, reflecting multichannel interference in the underlying multiphoton processes. These results establish relativistic plasma HHG driven by light springs as a route to bright VFCs for ultrafast angular-momentum spectroscopy and structured-light applications.

# 1. Introduction

Optical frequency combs have revolutionized precision science by providing a phase-coherent link between the time and frequency domains through a set of equally spaced spectral lines with well-defined phase relations.[1-3] Their impact spans precision spectroscopy,[4-6] optical clocks,[7-9] metrology,[2, 9, 10] waveform synthesis,[9] and ultrafast science.[9, 11] Extending this concept to structured light has recently attracted growing interest,[12, 13] as it would combine spectral precision with tailored spatial degrees of freedom. In particular, a vortex frequency comb (VFC), whose individual teeth carry well-defined orbital angular momentum (OAM), would provide a unique platform for simultaneous control of frequency, phase, and angular momentum, with promising applications in angular-momentum-resolved spectroscopy, high-capacity communication, and quantum information processing.[12, 13]

Extending optical vortex frequency combs to the extreme-ultraviolet (EUV) and soft-x-ray regimes is particularly desirable for attosecond science and ultrafast spectroscopy, yet it requires a nonlinear up-conversion mechanism that preserves both comb coherence and vortex structure. High-harmonic generation (HHG) is a natural candidate because it converts optical driving fields into coherent EUV and soft-x-ray radiation while retaining detailed information about the driver phase.[5, 14-17] In gas-phase HHG, phase-stabilized optical fields have enabled frequency-comb transfer to high harmonics,[18, 19] while vortex and other structured driving beams have enabled the generation of harmonics carrying OAM.[14, 20-22] These advances establish gas HHG as a coherent route toward structured short-wavelength radiation. However, gas HHG remains limited by ionization saturation, low conversion efficiency, and restricted scalability toward higher intensities and higher photon flux.

Plasma-surface HHG provides an attractive alternative. When an intense laser is reflected from an overdense plasma, the collective relativistic motion of the plasma boundary can up-convert the incident field into bright coherent harmonics[23, 24] without the ionization and damage constraints that limit gas targets. Owing to its high density and relativistic nonlinearity, plasma HHG offers favorable conversion efficiency,[25] robustness at extreme intensities,[26] and scalability toward bright attosecond EUV radiation.[27] These features make plasma HHG a particularly promising platform for structured high-frequency light sources beyond the reach of conventional gas-based HHG.

Yet the very properties that make plasma HHG attractive also make comb generation difficult. In contrast to gas-based comb up-conversion driven by phase-table pulse trains,[28] plasma HHG is sensitive to density gradient evolution,[29, 30] surface deformation,[27] laser contrast fluctuations,[26] and relativistic phase variations,[27, 31] all of which can degrade spectral regularity and coherence induced by the long time interference in pulse trains. These difficulties are even more severe for VFC generation, where one must create not only discrete equally spaced spectral lines but also preserve a well-defined OAM for each line. Therefore, in the present context, it is not feasible for the comb structure to be formed by taking together different harmonic orders, making establishing such a mechanism in relativistic plasma HHG an open challenge.

In this work, we propose a scheme based on plasma HHG to produce VFCs, in which each individual harmonic order itself splits into multiple discrete spectral lines that form a comb. We show that a relativistic light spring (LS)[32] provides the missing ingredient for generating EUV VFCs from plasma HHG, as illustrated in Fig.1. An LS is a spatiotemporally structured multicolor field with deterministic frequency-OAM correlation and fixed relative phases, making it ideally suited for imprinting both spectral discreteness and angular-momentum structure onto relativistic harmonic emission. Using three-dimensional (3D) particle-in-cell (PIC) simulations,[33] we demonstrate that a solid-density plasma driven by a relativistic-intensity LS emits pronounced odd harmonics, each of which is resolved into multiple equally spaced spectral lines carrying well-defined OAM. The comb spacing is inherited from the equally spaced frequency components of the driver, while angular-momentum conservation transfers the OAM structure of the LS to the emitted radiation, so that each harmonic order forms its own VFC. We further show that the number of comb teeth and their OAM increase with harmonic order, revealing an underlying multichannel-interference mechanism in the relativistic multiphoton process.

## 2. Results

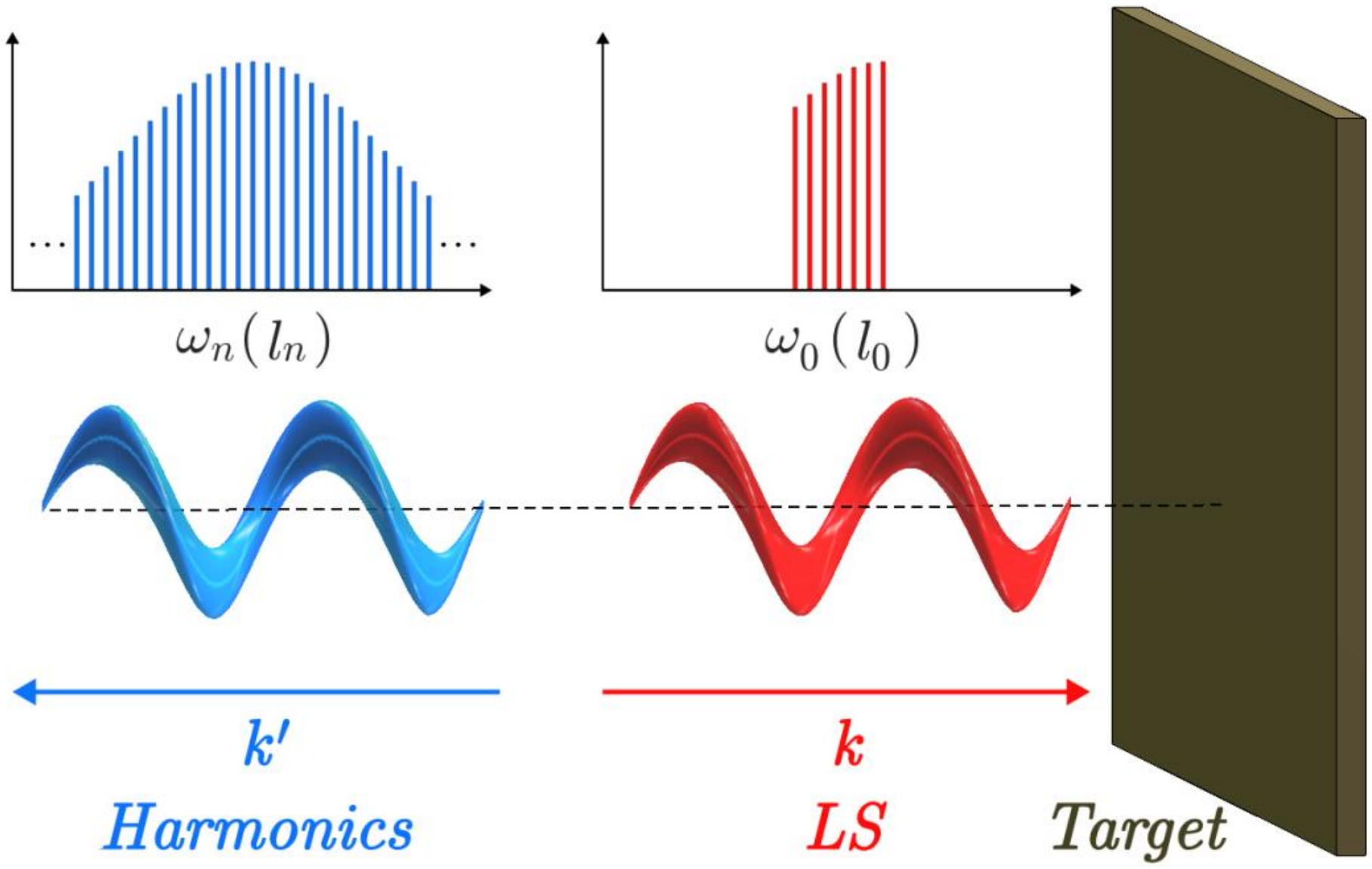

**Figure 1.** Schematic of the proposed setup. A light spring (indicated in red) is incident onto a solid plasma target. The harmonics in the form of VFCs (indicated in blue) are included in the reflected field. The upper right and upper left panels show the corresponding frequency (topology) spectra, respectively.

In the scheme of **Figure 1**, the driving LS is synthesized as a coherent superposition of $N = 7$ linearly polarized Laguerre-Gaussian (LG) modes ($p = 0$). The electric field may be written as

$$E_{\mathrm{LS}}(r, \varphi, t) = \sum_{s=1}^{N} E_0 \left( \frac{\sqrt{2}\, r}{w_0} \right)^{|l_{0,s}|} \exp\left( -\frac{r^2}{w_0^2} \right) \exp\left[ i \left( l_{0,s}\varphi - \omega_{0,s} t \right) \right], \tag{1}$$

where $E_0$ is the field amplitude, $(r, \varphi)$ are transverse polar coordinates, $w_0$ is the beam waist, and $(l_{0,s}, \omega_{0,s})$ denote the OAM and angular frequency of the $s$th component. The LS is formed by enforcing a linear frequency-OAM correlation,

$$\omega_{0,s} = \omega_{0,1} + (s - 1)\Delta\omega, \; l_{0,s} = l_{0,1} + (s - 1)\Delta l, \tag{2}$$

with $l_{0,1} = 3$, $\Delta l = 1$, and $\omega_{0,1} = 0.88\omega_0$, $\Delta\omega = 0.04\omega_0$. Here $\omega_0 = \omega_{0,4}$ denotes the central frequency of the LS, corresponding to a central wavelength $\lambda_0 = 2\pi c/\omega_0 = 0.8$ μm.

3D PIC simulations are performed as described in Methods.

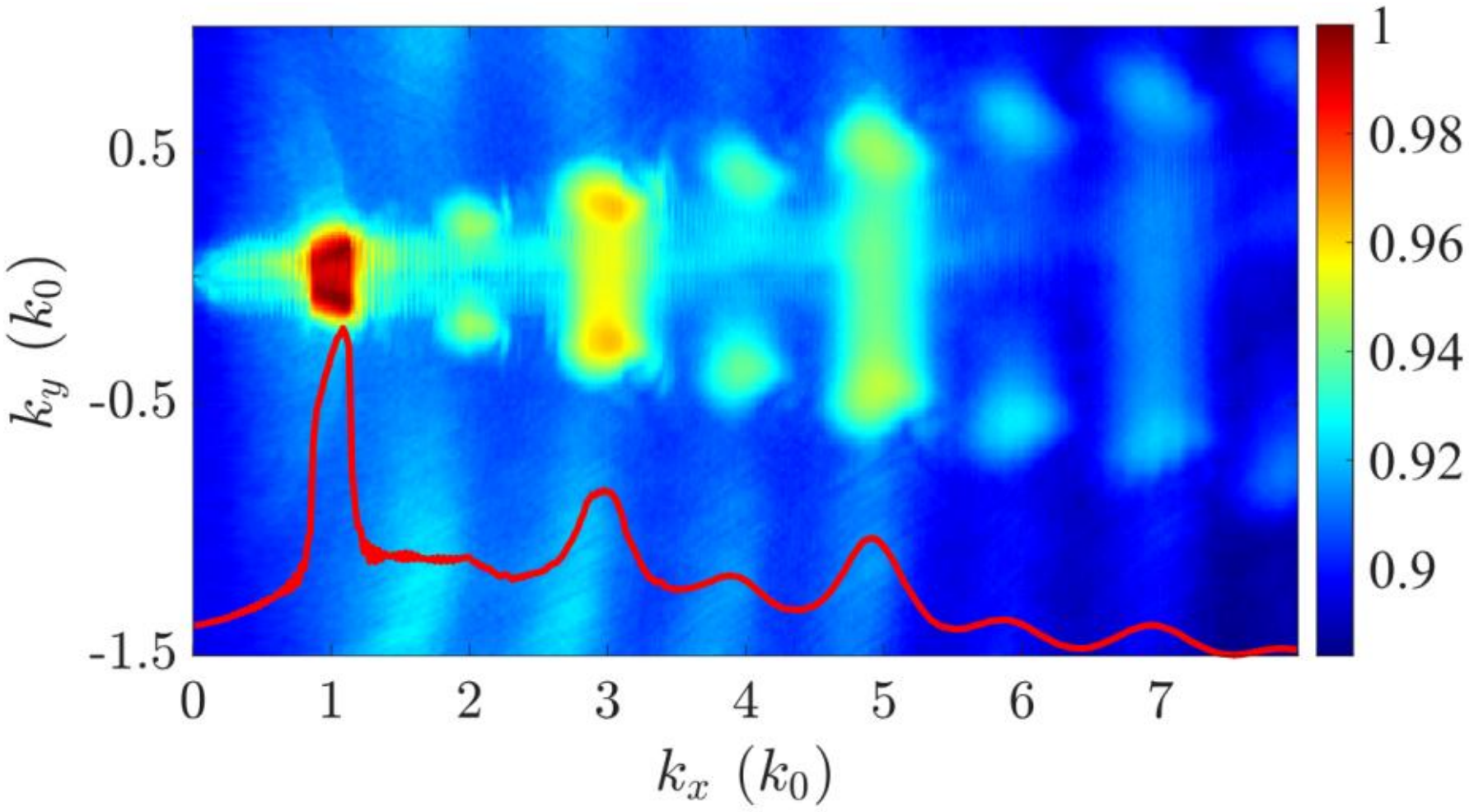

**Figure 2.** Phase-space spectrum of the electric field $E_y$ in the harmonics with normalizing to its maximum. The spectrum is obtained by integral over *z*-direction from a 3D Fourier transform of $E_y$ after the interaction is over ($t = 70T_0$ with $T_0 = 2\pi/\omega_0$). The axes are normalized by the wavenumber corresponding to the central frequency in the light spring. The red curve represents the one-dimensional spectrum (integrated along the $k_y$ and $k_z$ directions). The colormap shows the electric field amplitude normalized by its maximum value, with the logarithm subsequently taken.

While the classical relativistic oscillating mirror (ROM)[34] model captures plasma-surface HHG driven by a single Gaussian mode, a vortex-structured LS requires a generalized description, which we refer to as the vortex oscillating mirror (VOM) framework.[35] At relativistic intensities, the LS can be viewed as a coherent superposition of multiple Laguerre-Gaussian (LG) components that simultaneously illuminate the target. The transverse phase and OAM structure of the driver imprints an azimuthally modulated displacement on the plasma surface, whereas the longitudinal ponderomotive drive retains the familiar temporal dependence $\propto[1 - \cos(2\omega_0 t)]$. Consequently, the surface oscillates predominantly at $2\omega_0$, and the reflected radiation is dominated by odd harmonic orders, as shown in **Figure 2**, consistent with ROM selection rules. Weak even-order harmonics also appear in the spectrum, which are caused by the LS with spring structure acting on the target in a manner similar to oblique incidence. The following analysis focuses on the odd-order harmonics as an example.

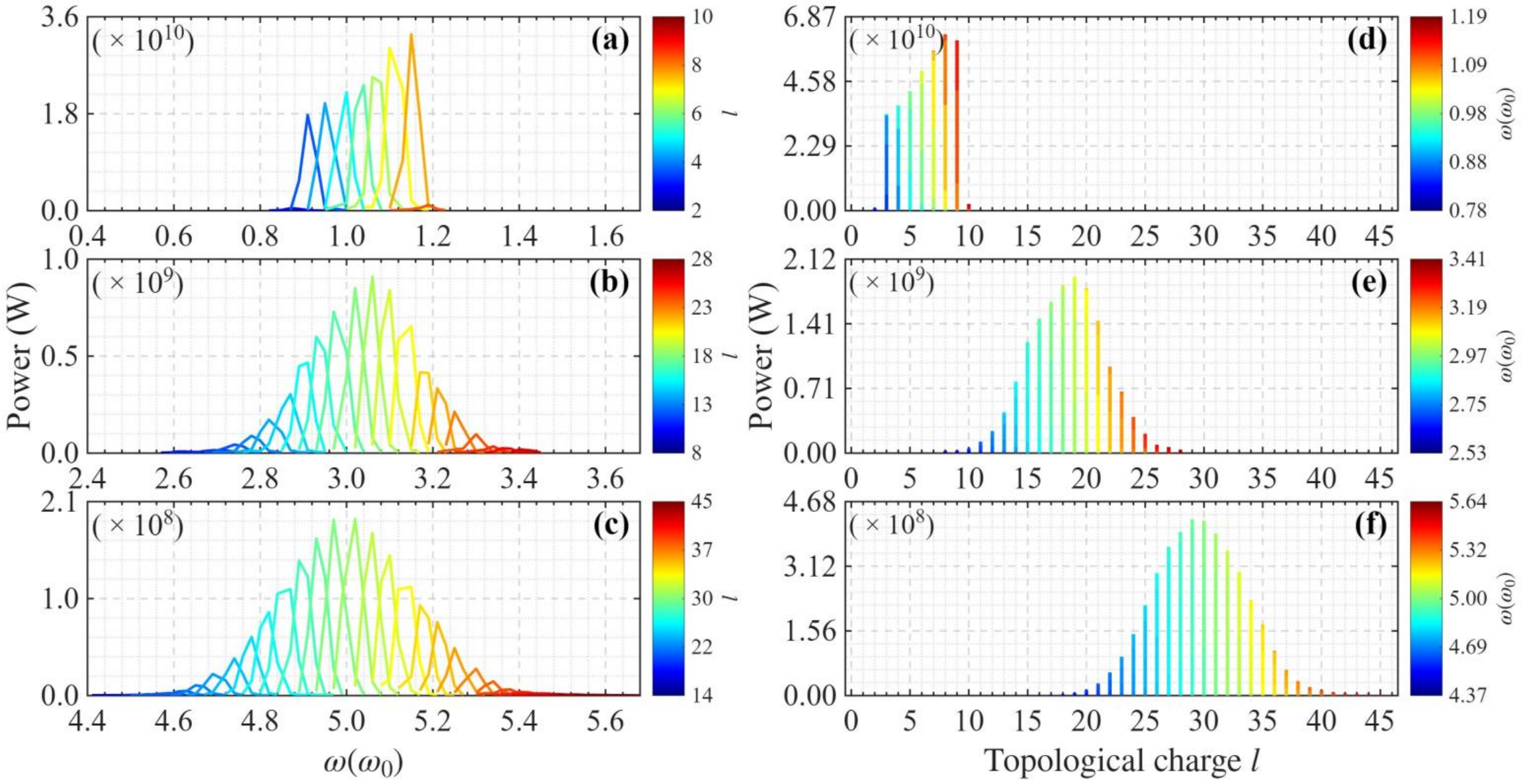

**Figure 3.** (a-c) Frequency spectrum distribution P-$\omega$ for the fundamental, third, and fifth harmonics. Different topological charges are represented by different colors. (d-f) Topological charge spectrum P-$l$ for the fundamental, third, and fifth harmonics. Different frequencies are represented by different colors. Data processing can be seen in Methods.

The multicolor nature of the LS introduces an additional spectral structure: the driver spectrum consists of discrete components separated by a uniform spacing $\Delta\omega$ [**Figure 3(a)**]. Relativistic HHG then acts as a nonlinear frequency synthesizer, so that each harmonic order is generated through all photon-combination channels drawn from the set of driving frequencies. As a result, a single harmonic order splits into multiple discrete spectral lines with spacing $\Delta\omega$, forming a frequency-comb structure within that harmonic. For the third harmonic, for example, the emitted frequency can take the form $\omega_{3,\mathrm{s}} = \omega_a + \omega_b + \omega_c$ with $\omega_{a,b,c}$ chosen from the LS components ($\omega_{0,1}$ to $\omega_{0,7}$). In our configuration this yields 19 distinguished and resolved teeth spanning $3\omega_{0,1}$ to $3\omega_{0,7}$ with uniform separation $\Delta\omega$, as shown in **Figure 3(b)**. Similarly, for the fifth harmonic, the emitted frequency can take the form $\omega_{5,\mathrm{s}} = \omega_a + \omega_b + \omega_c + \omega_d + \omega_e$ with $\omega_{a,b,c,d,e}$ chosen from the LS components ($\omega_{0,1}$ to $\omega_{0,7}$). In our configuration this yields 31 distinguished and resolved teeth spanning $5\omega_{0,1}$ to $5\omega_{0,7}$ with uniform separation $\Delta\omega$ as seen in **Figure 3(c)**.

Physically, this phenomenon arises from the existence of multiple nonlinear channels during the HHG process. According to energy conservation, each $n$th-order harmonic photon is generated by the conversion of $n$ driver photons. When the driving LS contains $s$ different frequencies ($\omega_{0,1}$ to $\omega_{0,s}$), these frequencies combine through different channels in the HHG process, with each channel corresponding to a specific harmonic frequency comb tooth. For the $n$th-order harmonic, the number of channels is $C(n+s-1, n)$, and the harmonic spans all frequencies ranging from $n\omega_{0,1}$ to $n\omega_{0,s}$ with an interval of $\Delta\omega$. The number of frequency comb teeth is $n(s-1)+1$, which implies that multiple channels may contribute to the same frequency comb tooth. As a result, the power fraction of such comb teeth is higher, leading to the formation of a harmonic optical frequency comb distribution as shown in **Figures 3(a)-(c)**. The relative phases of the frequency components in the LS are fixed, and the plasma surface response is a phase-locking process, which ensures that the multi-channel interference is always constructive, forming equally spaced comb teeth. The non-uniform power distribution of the comb teeth in **Figure 3** precisely reflects the multi-channel degeneracy effect: the same comb tooth corresponds to multiple photon combination pathways, and the path weights of different combinations (determined jointly by the intensity envelope of each LG mode and the nonlinear coupling efficiency) dictate the final power of that comb tooth.

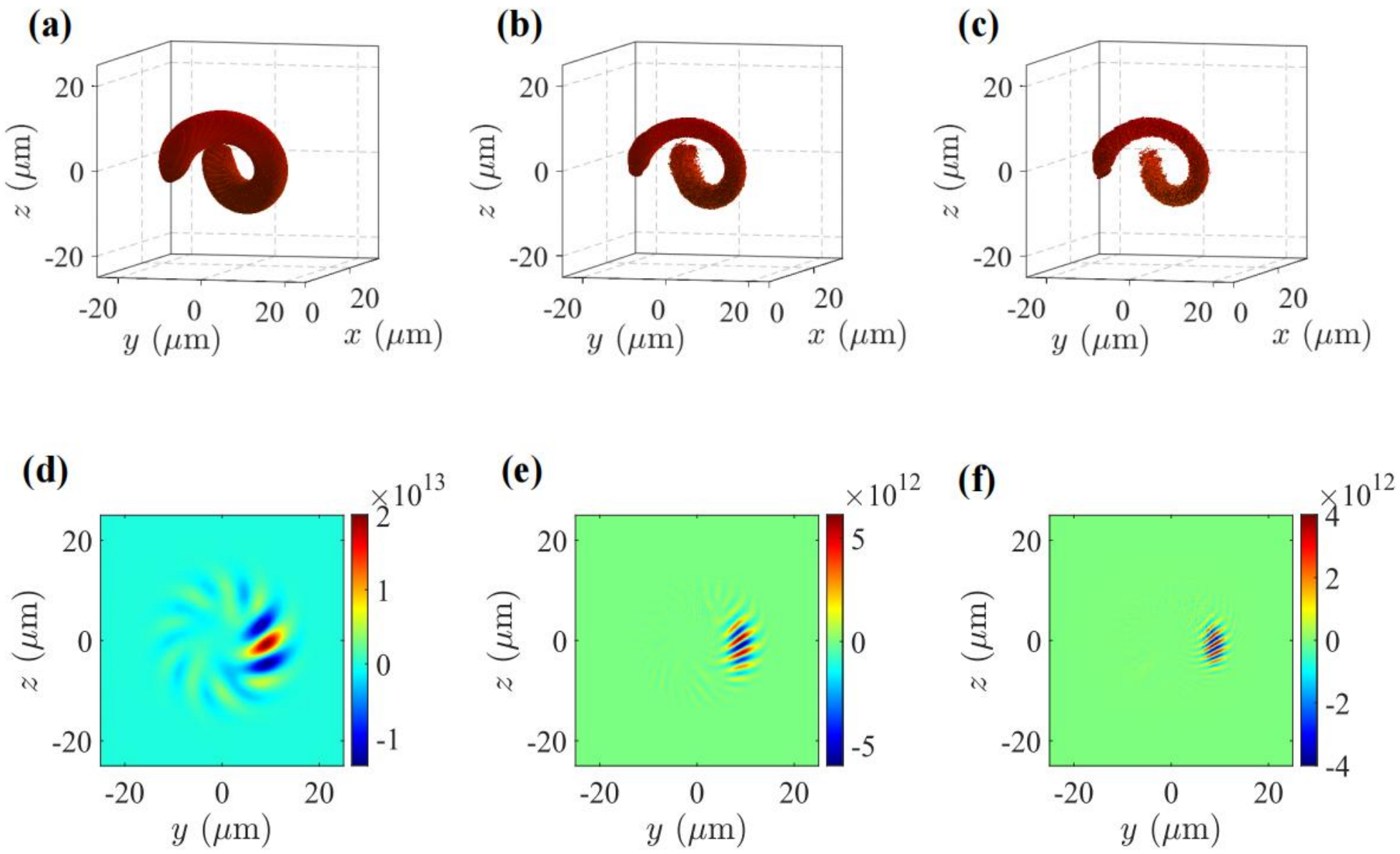

**Figure 4.** 3D intensity distribution and transverse electric field distribution for the fundamental, third, and fifth harmonics: (a-c) show the 3D isosurface intensity distributions (the isosurface value corresponds to 8% of the maximum intensity of each harmonic); (d-f) show the transverse electric field $E_y$ distribution in the $y$-$z$ plane at the peak of each harmonic.

In **Figures 3(a)-3(c)**, different colors represent the power contributions from different topological charges $l$. Within each comb tooth, the power of one particular $l$ is absolutely dominant, and this $l$ is identified as the primary topological charge of that tooth. The other colored lines appearing within the spread of the same comb tooth indicate low-power OAM contributions at that frequency, but their powers are far below that of the dominant mode and do not affect the unambiguous identification of the tooth’s corresponding $l$.

To quantify the OAM transfer, we analyze the OAM spectra of the reflected radiation as shown in **Figure 3(d) and (e) and (f)**. The fundamental retains essentially the incident OAM content ($l_{0,s}$ = 3-9), whereas the higher harmonics develop a broadened, continuous integer distribution of $l$ values. This behavior reflects the combinatorial mode coupling intrinsic to the multicomponent LS: unlike a single-mode driver, where one expects the discrete scaling $l_n \approx nl_0$, the $n$th harmonic is synthesized by summing the OAM carried by the constituent photons. For the same reason referring to the multi-channels during the HHG process, for the third harmonic, the allowed values follow $l_{3,s} = l_a + l_b + l_c$ with $l_{a,b,c} \in \{3,\ldots,9\}$, producing a contiguous set of integers from 9 to 27 through different combinations, as shown in **Figure 3(e)**. The resulting OAM distributions become increasingly weighted toward larger $l$ for higher orders. From power-weighted averages we obtain $\langle l \rangle$ = 6.3, 18.2, and 29.3 for the fundamental, third, and fifth harmonics, respectively.

As an independent cross-check, we also evaluate the mean angular momentum from the radiated momentum density, $\boldsymbol{L} = \int \boldsymbol{r} \times \boldsymbol{p} \mathrm{dV}$ with $\boldsymbol{p} = \varepsilon_0(\boldsymbol{E} \times \boldsymbol{B})$. This yields $\langle l \rangle$ = 6.6, 19.5, and 29.6 for the fundamental, third, and fifth harmonics, in close agreement with the spectral averages above. The mean OAM increases approximately linearly with harmonic order, in quantitative agreement with the VOM predictions, establishing the VOM framework as a consistent description of relativistic HHG driven by spatiotemporally structured vortex fields. It should be pointed out here that the generation of the frequency comb in our scheme does not depend on whether the driving light carries OAM. That is, when the driving light does not carry OAM, the resulting OFC also does not carry OAM. When the driving light carries OAM, however, OAM - as another property of light - also satisfies the coherent synthesis relation during the nonlinear HHG process, meaning that both energy conservation and angular momentum conservation are simultaneously satisfied.

In addition to discretizing the spectrum, the LS encodes OAM through the azimuthal phase of each LG component, producing a helical motion of the driven surface and imprinting a corresponding vortex phase on the emitted harmonics. **Figure 4** shows the transverse-field distributions for the fundamental, third, and fifth harmonics, all of which exhibit clear helical topology. In the transverse plane the field forms discrete intensity petals, whose multiplicity increases with harmonic order, consistent with an increasing OAM in the emitted radiation. These observations provide direct evidence that the OAM content of the LS is efficiently mapped onto the high harmonics through angular-momentum conservation in the relativistic nonlinear interaction.

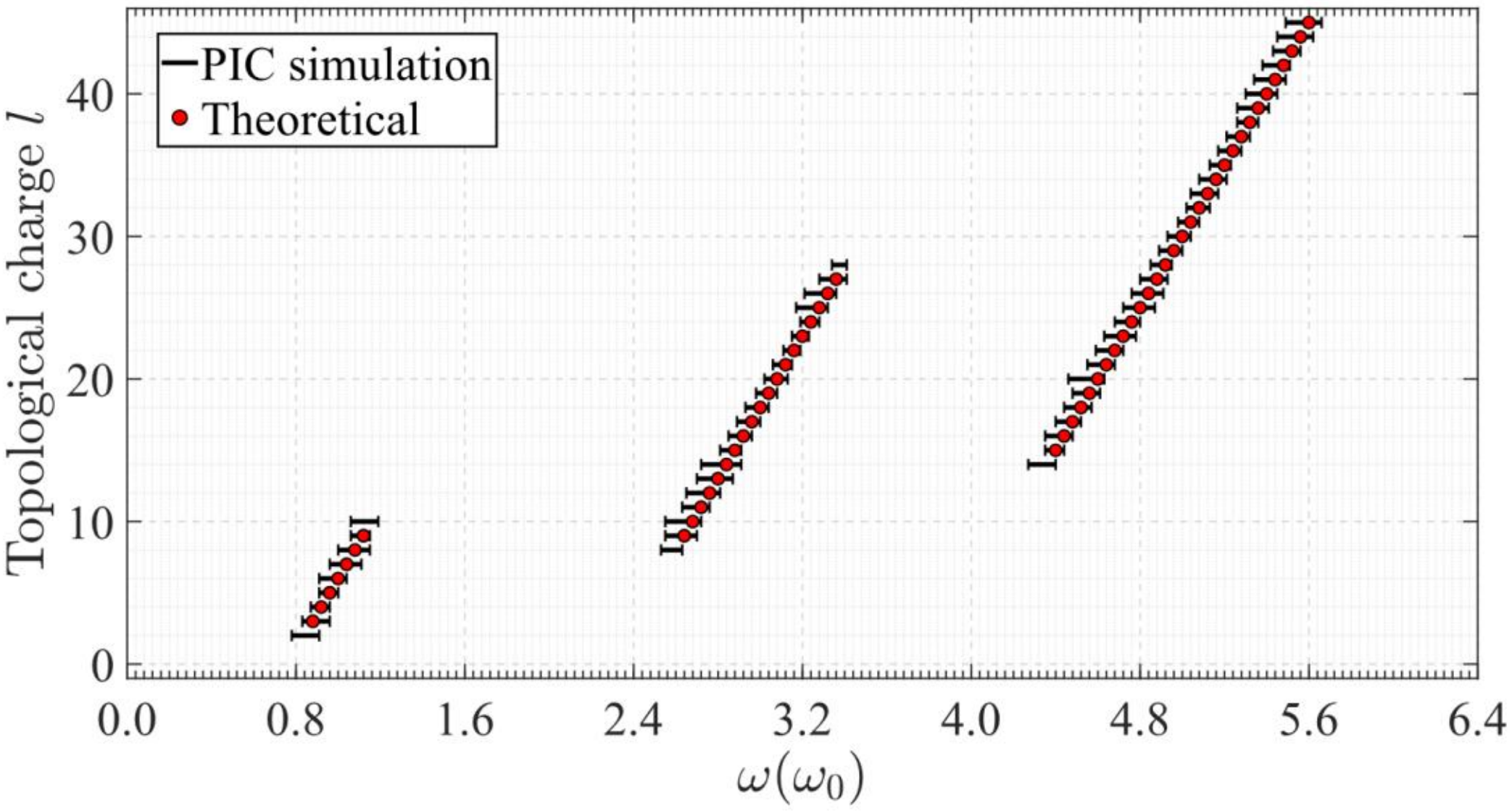

**Figure 5.** Correspondence between optical frequency comb teeth and their topological charges: The black short lines are derived from the PIC simulation, and the red dots represent the theoretically expected values.

As shown in **Figure 3**, in the present scheme, the frequency-comb and OAM structures are not independent but are intrinsically correlated at the level of individual comb teeth. Each tooth within the $n$th harmonic corresponds to a specific multichannel synthesis path in which $n$ driving photons are drawn from the discrete LS components. For a given channel, the emitted photon frequency and OAM satisfy the simultaneous selection rules based on the above analysis

$$\omega_{n,s} = n\omega_{0,1} + (s - 1)\Delta\omega,\ l_{n,s} = nl_{0,1} + (s - 1)\Delta l, \tag{3}$$

where ($\omega_{n,s}$, $l_{n,s}$) denotes the frequency and OAM assigned to the $s$th tooth in the $n$th harmonic. This immediately yields an explicit frequency-OAM correlation for the $n$th-harmonic comb,

$$l_{n,s} = nl_{0,1} + \frac{\Delta l}{\Delta\omega}\left(\omega_{n,s} - n\omega_{0,1}\right). \tag{4}$$

**Equation (4)** shows that, within a given harmonic order, comb teeth at higher frequencies carry proportionally larger OAM, with a universal slope set by the LS structure. Different photon-combination channels can contribute to the same tooth index $s$ (and hence the same $\omega_{n,s}$), but the deterministic $l$-$\omega$ mapping under the LS ensures that all channels leading to the same $s$ also yield the same $l_{n,s}$, so the tooth retains a well-defined OAM despite multichannel interference. As a result, a VFC will be generated within each harmonic forms. This joint spectral-topological structure provides direct control over the frequency and OAM of the emitted radiation and constitutes the defining signature of the VFC generated in the relativistic plasma regime, seen in **Figure 5**.

Through the nonlinear process of HHG, the OAM carried by the driving vortex beam can be readily transferred to the harmonics. The above analysis confirms that when the driving light is a LS comprising multiple frequencies and topological charges, each harmonic order exhibits the characteristics of a VFC. It is important to emphasize here that, compared to optical components or gas-based HHG mechanisms, plasma as a nonlinear medium offers significant advantages in terms of the damage threshold. Consequently, the driving light can adopt relativistic intensities, resulting in the generation of harmonic VFCs with intensities several orders of magnitude higher than those produced by traditional methods, approaching the relativistic regime, as shown in **Figure 4**. By increasing the intensity of the driving light, higher-order harmonics with a greater number of comb teeth can be obtained, thereby significantly broadening their potential applications.

On the other hand, considering experimental feasibility, this scheme for generating vortex VFCs is based on the plasma HHG mechanism. There have been numerous experimental results reported on plasma HHG,[35, 36-40] and the only difference between this scheme and those is the driving beam. In practice, regarding the generation of relativistic-intensity LS, one method is beam combining by controlling the phase and frequency of LG beamlets before their combination, ultimately obtaining the spring light required. Furthermore, similar to the principle of generating LG light using a light fan target, the LS can also be produced directly by designing a specially structured spiral phase plate and directing an ordinary Gaussian beam onto it, which is currently a subject of our ongoing research.

## 3. Discussion

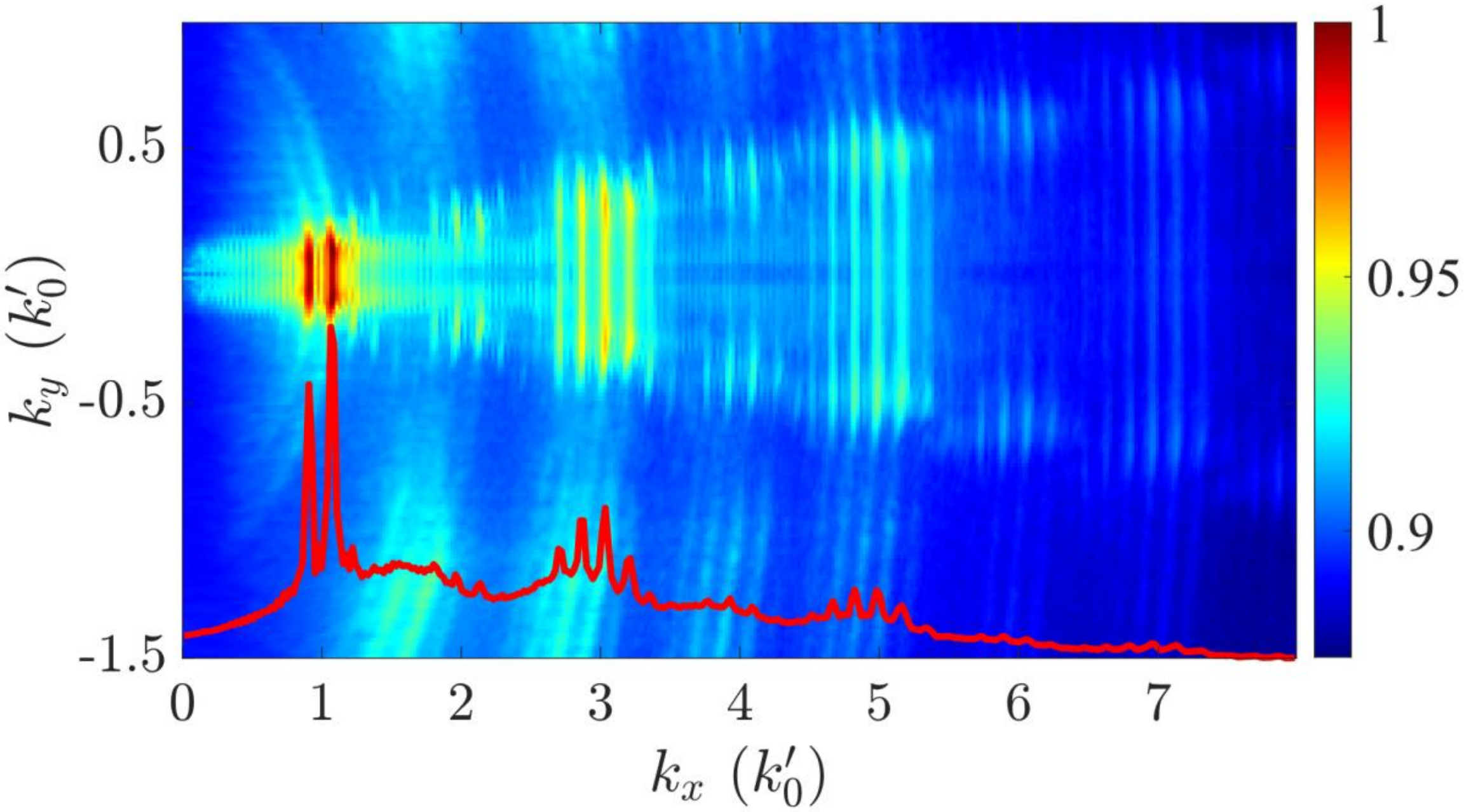

**Figure 6.** Phase-space spectrum of the electric field $E_y$ in the harmonics with normalizing to its maximum. The spectrum is obtained by integral over $z$-direction from a 3D Fourier transform of $E_y$ after the interaction is over. Here the driving light spring is composed of only two LG components with frequency spacing $\Delta\omega = 0.16\omega_0$ and topological charge spacing $\Delta l = 4$ ($l = 3$ and 7). The axes are normalized by the wavenumber $k_0' = 0.96k_0$, which corresponds to the central frequency $0.96\omega_0$ of the driving light spring. The red curve represents the one-dimensional spectrum (integrated along the $k_y$ and $k_z$ directions). The colormap shows the electric field amplitude normalized by its maximum value, with the logarithm subsequently taken.

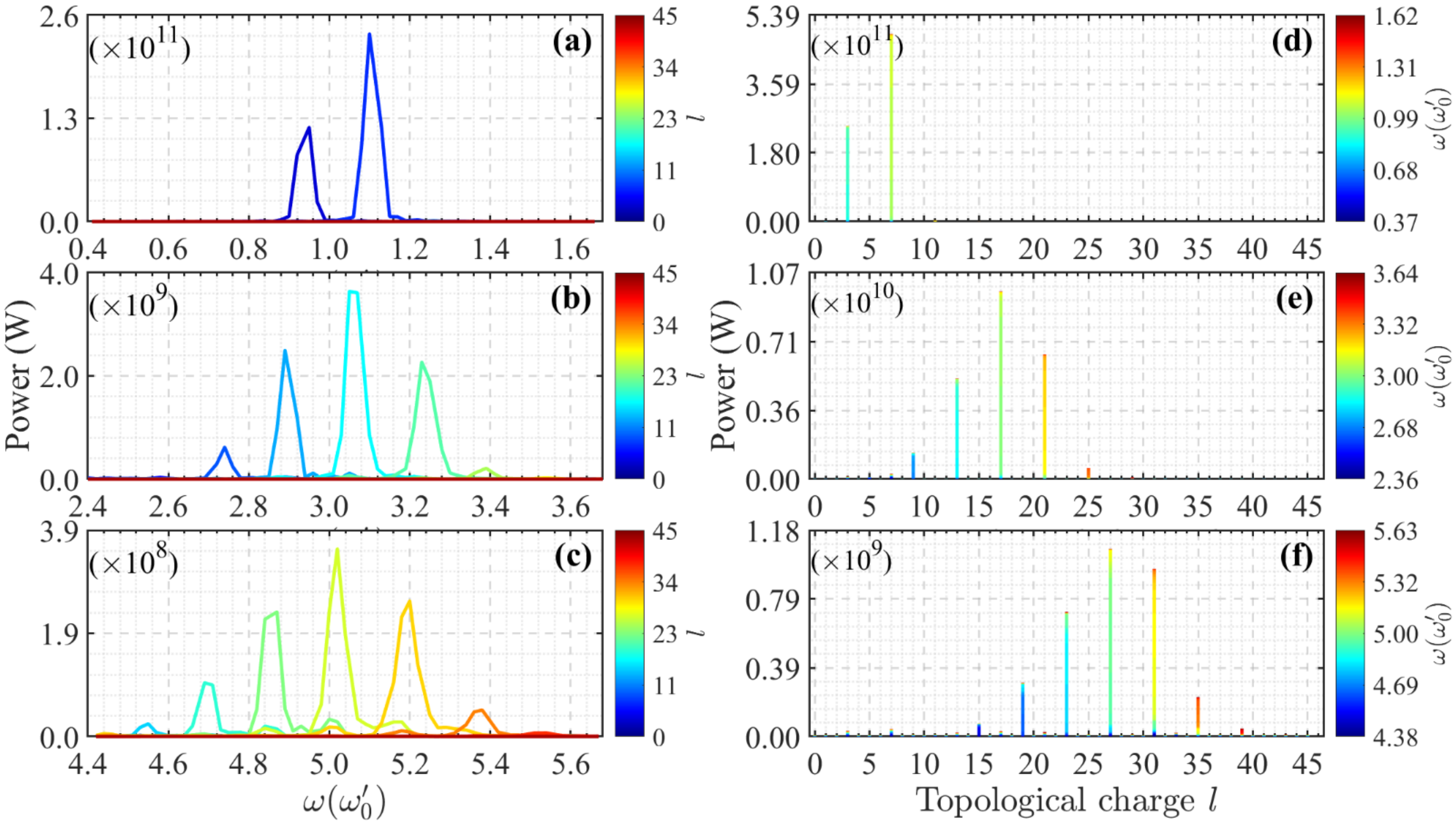

**Figure 7.** (a-c) Frequency spectrum distribution P-$\omega$ for the fundamental, third, and fifth harmonics, obtained from the same two-component light spring as in **Figure 6** ($\Delta\omega = 0.16\omega_0$, $\Delta l = 4$, $l = 3$ and 7). The frequency axis is normalized by $\omega_0' = 0.96\omega_0$, which is the central frequency of the driving light spring. Different topological charges are represented by different colors. (d-f) Topological charge spectrum P-$l$ for the fundamental, third, and fifth harmonics. Different frequencies are represented by different colors. Unlike **Figure 3**, these spectra are derived directly from the $P(l,\omega)$ without the peak-band extraction procedure described in Section 5.2.3.

As shown in **Figure 3**, when the driving light spring is synthesized from seven LG components with frequency spacing $\Delta\omega = 0.04\omega_0$, the spectra of the comb teeth overlap due to the limited temporal and spatial resolution. To further verify the authenticity of the comb teeth, we have performed simulations with a driving light spring composed of only two LG components, with frequencies $\omega_{0,1} = 0.88\omega_0$ and $\omega_{0,2} = 1.04\omega_0$ corresponding to topological charges $l = 3$ and 7, respectively, giving a frequency spacing $\Delta\omega = 0.16\omega_0$ and a topological charge spacing $\Delta l = 4$, while keeping the same plasma density and thickness as in the seven-component case. **Figure 6** shows the reflected spectrum, which is the raw spectrum obtained directly from the Fourier transform of the PIC simulation results without any comb-tooth extraction or narrowband filtering. In this figure, discrete and equally spaced spectral lines within each harmonic order are clearly resolved, with a spacing of $\Delta\omega = 0.16\omega_0$, which for a driver composed of two frequency components yields $n+1$ teeth for the $n$th harmonic, ranging from $n\omega_{0,1}$ to $n\omega_{0,2}$, consistent with the physical law of comb spacing observed in the seven-component case. Furthermore, **Figure 7** presents the $P(\omega)$ and $P(l)$ spectra directly calculated from the same raw data, also without any filtering or comb-tooth extraction. It can be clearly observed that the frequency peak spacing of the comb teeth in each harmonic is $\Delta\omega = 0.16\omega_0$, and the corresponding topological charge spacing is $\Delta l = 4$. According to **Equation (3)**, the theoretical predictions are as follows: for the third harmonic ($n = 3$), four teeth are predicted with primary topological charges of 9, 13, 17, and 21, respectively; for the fifth harmonic ($n = 5$), six teeth are predicted with primary topological charges of 15, 19, 23, 27, 31, and 35, respectively. The simulation results in **Figure 7** exhibit exactly these topological charges at the corresponding frequency positions, with both the frequency spacing $\Delta\omega = 0.16\omega_0$ and the topological charge spacing $\Delta l = 4$ being in full agreement with the theoretical predictions. This result directly demonstrates that the comb structure is intrinsically generated in the physical process, rather than being a filtering artifact arising from data processing.

It is well known that pre-plasma does affect the conversion efficiency of HHG, however, the equal spacing of the comb teeth and the OAM-frequency correlation are determined by the spectral structure of the driving field and are not affected by the pre-plasma. To simplify the simulations and clarify the underlying physics, we adopted a uniform-density plasma in this work. In addition, recent experiments have demonstrated the generation of relativistic-intensity light springs carrying frequency-OAM correlation via coherent beam combination techniques,[41] and the experimental scheme for plasma HHG is also relatively mature. Therefore, our scheme is experimentally feasible with current technology.

## 4. Conclusion

In summary, this work employs 3D PIC simulations to investigate the physical process of HHG driven by relativistically LS interacting with solid plasma targets. The results indicate that after the interaction between the LS and the plasma target, significant high-order harmonics are generated in the reflected light, predominantly consisting of odd-order harmonics. Each harmonic order exhibits a distinct spiral spatial structure, confirming that OAM is effectively transferred and conserved during the nonlinear HHG process. More importantly, as the driving LS contains multiple frequency components, these frequencies combine through different channels during the nonlinear HHG process. Consequently, each generated harmonic order manifests as a VFC, and the number of comb teeth is proportional to both the number of frequency components in the driving light and the harmonic order.

HHG is a primary method for generating ultraviolet light sources. Therefore, this study theoretically demonstrates the potential of utilizing LS-plasma interactions to produce ultraviolet VFCs. Enhanced by the addition of angular momentum, the VFCs generated by this scheme hold significant application potential in fields such as ultrafast frontier spectroscopy, precision measurement, and quantum information processing. As a novel type of coherent light source, it provides a powerful tool for exploring the internal world of atoms and molecules and for testing fundamental laws of physics.

## 5. Methods

### 5.1 Particle-in-cell simulations

We perform 3D PIC simulations using the EPOCH PIC code (version 4.14.0) in a domain of 33 μm ($x$)×50 μm ($y$)×50 μm ($z$) discretized on an 1815×500×500 grid. The simulation includes two particle species: electrons and protons (mass ratio $m_p/m_e = 1836.2$, no immobile background). Both species are initialized with zero-temperature (cold plasma) distributions with proton density set equal to electron density to maintain charge neutrality. A solid-density plasma slab of thickness 2 μm is located at $30\ \mu m < x < 32\ \mu m$ with electron density $n_e = 20n_c$, where $n_c = 1.74 \times 10^{21}\ cm^{-3}$ is the critical density at $\omega_0$. The LS pulse enters the simulation at $t = 0$ with normalized vector potential $a_0 = 1$, focal waist $w_0 = 7\ \mu m$, and full duration $20T_0$ with flat-top temporal profile where $T_0 = 2\pi/\omega_0$. Here $a_0 = 1$ is defined based on the peak electric field of each individual LG component, not on the peak of the total field after coherent superposition; the peak of the total field is governed by the coherent addition of the seven components. The corresponding peak field is $E_0 = a_0 m_e \omega_0 c/e = 4.01 \times 10^{12}\ V/m$, where $m_e$ is the electron mass, $e$ is the elementary charge, and $c$ is the speed of light. The time step is determined by the CFL condition with dt-multiplier = 0.999 to guarantee numerical stability. The boundary conditions are configured as follows: a simple-laser boundary is applied at x-min to allow the injection of the driving laser, while simple-outflow boundaries are used at all other boundaries to ensure that outgoing electromagnetic waves and particles can freely leave the domain without unphysical reflections. In addition, current smoothing is applied to suppress numerical noise arising from macro-particle discretization. These settings are standard in the EPOCH code.

## 5.2 Data processing for Figure 3

### *5.2.1. Frequency Domain Filtering*

A Fourier transform is applied to the 3D electric field $E_y$ obtained from PIC simulations at time $t = 70T_0$ (the moment when the laser-target interaction ends), yielding the frequency spectrum. The frequency domain is discretized with a frequency interval of $\delta\omega = 0.01\omega_0$. For each interval $\delta\omega$, the filtered spectrum is transformed back via inverse Fourier transform to obtain the time-domain electric field distribution over a bandwidth of $\delta\omega$.

### *5.2.2. Topological Charge Spectrum Analysis*

For the electric field pulses corresponding to each bandwidth $\delta\omega$, an arbitrary cross-sectional plane of the electric field $E_y(y,z)$ is extracted and transformed from Cartesian coordinates to polar coordinates. In the polar coordinate system $(r, \Phi)$, the radial range is $r \in [0, r_{\text{max}}]$ and the azimuthal angle is $\Phi \in [-\pi, \pi]$. For all topological charge modes ($l = 0,1,2,\ldots$), the power of each mode is calculated as: $P_l = \frac{1}{2}\varepsilon_0 c \int_0^{r_{max}} |a_l(r)|^2 r dr$, where $a_l(r) = \frac{1}{2\pi}\int_0^{2\pi} E_y(r,\phi)e^{-il\phi}\, d\phi$. This results in a two-dimensional power matrix $P(l,\omega)$, representing the power distribution of each topological charge across different frequencies.

### *5.2.3. Obtaining the Frequency Spectrum $P(\omega)$ and Topological Charge Spectrum $P(l)$ from $P(\omega,l)$*

Based on the spectral characteristics shown in **Figure 2**, three typical frequency ranges are selected for analysis:

Range 1: ($0.36\omega_0$, $1.64\omega_0$), covering the fundamental frequency;

Range 2: ($2.36\omega_0$, $3.64\omega_0$), covering the third harmonic;

Range 3: ($4.36\omega_0$, $5.64\omega_0$), covering the fifth harmonic.

For the spectrum of each $l$, if a peak exists within the harmonic frequency range mentioned above, all frequency points in the continuous band where the peak is located are included in the following analysis, leading to **Figure 3**. In this figure, panels (a-c) show, for the fundamental, third harmonic, and fifth harmonic ranges respectively, the variation of power with frequency for different $l$. Panels (d-f) show, for the same frequency ranges, the power contribution of each frequency component to each $l$.

It is worth noting here that, based solely on the spectra shown in **Figure 3(a) and (b) and (c)**, there is partial overlap between adjacent comb teeth. However, since the comb tooth width corresponding to the same topological charge is well-defined, the overlapping part can be resolved with the aid of the topological charge.

## Acknowledgements

This study was supported by the National Natural Science Foundation of China (grant numbers 12475247, 12535015 and U2530213). The authors gratefully acknowledge Xiaofei Li and Qianlong Wang for helpful discussions.

## Data Availability Statement

All data needed to evaluate the conclusions of the paper are present in the paper.

## Conflict of Interest

The authors declare no conflict of interest.